# Anodic Stability of Battery Cell Hardware in LiFSI-Based Electrolytes

Junxian Liu,[1,2] Jaehyeon Kim,[1,2] Lalith Krishna Samanth Bonagiri,[1,2] and Yingjie Zhang[1,2,3]*

[1] Department of Materials Science and Engineering, University of Illinois, Urbana, Illinois 61801, United States
[2] Materials Research Laboratory, University of Illinois, Urbana, Illinois 61801, United States
[3] Beckman Institute for Advanced Science and Technology, University of Illinois, Urbana, Illinois 61801, United States

*Correspondence to: yjz@illinois.edu

**Abstract:** Pushing rechargeable lithium batteries to higher operating voltages increases energy density but also accelerates oxidative side reactions and corrosion of metallic cell components. Despite their critical importance, the underlying factors governing anodic stability of the cell hardware remain poorly understood. Here we bridge the gap by systematically investigating the anodic stability of multiple conductors and electrolytes, including stainless steel (SS), aluminum (Al), and titanium nitride (TiN) in six lithium bis(fluorosulfonyl)imide (LiFSI) electrolytes spanning carbonate- and ether-based solvents and concentrations from 1.0 to 4.0 M. Increasing LiFSI concentration consistently enhances ion pairing in the electrolyte and suppresses corrosion of stainless steel and aluminum. In contrast, solvent effects are strongly metal-specific: ether-based electrolytes mitigate aluminum corrosion but intensify stainless-steel degradation relative to carbonate electrolytes. TiN exhibits minimal anodic response across all formulations and reduces hardware-induced parasitic reactions during long-term cycling. These findings demonstrate that anodic stability is an interfacial property governed jointly by electrolyte formulation, interfacial chemistry, and battery hardware identity.

## 1. Introduction

The pursuit of higher-energy-density lithium batteries has accelerated the development of high-voltage cathodes and lithium-metal anodes, placing increasingly stringent demands on electrolyte and cell-hardware stability.[1–3] As cut-off voltages increase, current collectors and other structural metals face increasingly oxidative interfacial chemistry that can degrade cell performance before active materials reach their intrinsic limits.[3–5] Aluminum has become the standard cathode current collector in lithium-ion batteries owing to its low density, high electrical conductivity, low cost, and ability to form a protective passive surface layer under typical operating conditions.[3,6] Its compatibility with conventional $LiPF_6$-based electrolytes is reinforced by the formation of self-limiting aluminum passivation through $PF_6^-$ decomposition and the formation of fluoride-rich, $AlF_3$-containing surface layers.[3,5,7] However, $LiPF_6$ suffers from limited thermal and hydrolytic stability and can generate corrosive HF-containing species.[3,5] To overcome these limits, LiFSI has emerged as an attractive alternative owing to its favorable ionic transport, high thermal stability, and ability to form inorganic-rich interphases that support stable lithium-metal cycling.[8–10] These properties have motivated increasing use of LiFSI in both carbonate- and ether-based electrolyte formulations.[8–12]

Despite these advantages, the anodic stability of LiFSI electrolytes remains a major materials-compatibility challenge. Imide-based electrolytes are known to promote corrosion of metallic components under positive polarization, particularly aluminum current collectors and stainless-steel cell hardware.[4,5,13] Aluminum corrosion is strongly affected by salt concentration, solvent identity, electrolyte purity, and the formation of fluorinated passivation products; dilute LiFSI electrolytes can exhibit substantial aluminum dissolution and pitting, whereas increasing salt concentration often improves passivation.[7,11,14–19] Stainless steel can be even more susceptible to corrosion, exhibiting pronounced anodic dissolution at potentials near or above ~3.9 V versus $Li/Li^+$, directly overlapping with the operating window of Ni-rich layered metal oxide cathodes such as NMC.[1,20] Passive-film breakdown, trace impurities, $FSI^-$-derived species, and the solubility and transport of metal-containing corrosion products have all been implicated as factors contributing to stainless-steel degradation.[13,20–24] Consequently, the apparent oxidative stability of a LiFSI electrolyte can be strongly influenced by corrosion of the metallic hardware used during electrochemical testing.[4,5,20,23]

Previous studies have established that LiFSI corrosion is sensitive to several coupled variables.[7,11,12,14–17,20] Increasing LiFSI concentration alters the $Li^+$–$FSI^-$ coordination environment and generally suppresses anodic corrosion, while solvent chemistry influences ion dissociation, interfacial reactions, and the dissolution or retention of corrosion products.[12,16,17,25–28] Metal identity introduces an additional variable because aluminum and stainless steel differ not only in the nature and stability of their passive films, but also in the chemistry, solubility, and transport behavior of metal-anion complexes and corrosion products formed at the electrolyte–metal interface.[7,17,20,23,24,29–31] Consequently, the same electrolyte formulation may produce distinct dissolution and passivation pathways on different metals. Although corrosion of both aluminum and stainless steel has been investigated extensively, these interfaces are commonly evaluated separately, and direct comparisons of the same electrolyte formulation across different metallic components under identical cell configurations remain limited.[4,7,14,17,20,23,24] Therefore, how electrolyte formulation and hardware identity jointly govern the balance between passivation and corrosion remains insufficiently resolved. Moreover, conventional coin-cell measurements can contain overlapping contributions from corrosion of the intended test surface and parasitic reactions on surrounding metallic hardware.[20,21] If the cell hardware is itself susceptible to corrosion, the measured anodic response cannot be unambiguously attributed to the intended test material. Thus, a systematic evaluation that independently varies salt concentration, solvent identity, and exposed hardware material while minimizing background corrosion from the cell architecture is needed to isolate the intrinsic corrosion response of the intended metallic hardware–electrolyte interface.

Here, we systematically evaluated the anodic stability in LiFSI electrolytes by varying salt concentration, solvent identity, and cell hardware material within geometry-matched coin-cell configurations. Six electrolytes containing 1.0, 2.5, or 4.0 M LiFSI in carbonate- or ether-based solvents were examined in contact with stainless steel, aluminum, and titanium nitride. Raman spectroscopy was used to track the concentration-dependent evolution of $Li^+$–$FSI^-$ coordination, while electrochemical measurements and post-mortem surface characterization resolved the corresponding interfacial stability of each hardware material. We identified a broadly consistent concentration effect across the corrosion-prone metallic interfaces: increasing LiFSI concentration suppresses corrosion of both stainless steel and aluminum. In contrast, the influence of solvent identity was strongly substrate-dependent, with ether-based electrolytes mitigating aluminum corrosion but intensifying stainless-steel degradation relative to carbonate electrolytes. TiN remained electrochemically stable across all six electrolyte formulations, providing a background for separating hardware-induced parasitic reactions. These results demonstrate that anodic stability in LiFSI electrolytes emerges from the coupled effects of solvation environment, interfacial chemistry, and hardware identity, revealing that electrolyte formulation and cell architecture must be engineered together when designing corrosion-resistant high-voltage batteries.

# 2. Experimental Section

## 2.1. Electrolyte Preparation

Electrolytes containing 1.0, 2.5, or 4.0 M lithium bis(fluorosulfonyl)imide (LiFSI, >99.9%, MSE Supplies) were prepared in either ethylene carbonate/diethyl carbonate (EC/DEC, 1:1 by volume; EC, 99.99%, MSE Supplies; DEC, ≥99.0%, Sigma-Aldrich) or 1,2-dimethoxyethane (DME, 99.5%, Sigma-Aldrich). All electrolyte preparation and cell assembly were performed in an argon-filled glovebox with $O_2$ and $H_2O$ concentrations below 0.5 ppm. DME was dried over 0.3 nm molecular sieves (Sigma-Aldrich) for 72 h before use, and the water content of all solvents was confirmed by Karl Fischer titration to be below 30 ppm. LiFSI was vacuum-dried before dissolution, and the electrolytes were stirred until homogeneous solutions were observed.

## 2.2. Titanium Nitride Coating

TiN coatings were deposited using an AJA ORION 3 magnetron sputtering system. A 10 nm Ti adhesion layer was first deposited onto the substrate, followed by a 100 nm TiN overlayer. Sputtering was performed under an Ar/$N_2$ atmosphere with Ar and $N_2$ flow rates of 40 and 1 sccm, respectively. The Ti and TiN deposition rates were approximately 0.62 and 0.46 Å $s^{-1}$, respectively.

## 2.3. Preparation of Electrode Materials and Cell Components

Commercial $LiNi_{0.8}Mn_{0.1}Co_{0.1}O_2$ (NMC811) cathodes (Beyond Battery) were used as received. Three types of CR2032 cell hardware were used: (i) SS316L stainless-steel hardware (Landt International Inc.); (ii) aluminum-clad SS304 hardware (MTI Corporation); and (iii) TiN-coated hardware prepared as described above. TiN-coated components were used as the surrounding cell hardware to minimize background anodic reactions, while the spacer served as the corrosion-test working electrode. The spacer was made of SS316L, aluminum or TiN, thereby deliberately exposing the selected material to the electrolyte for evaluation of its anodic corrosion behavior. Lithium metal chips (99.9%, MTI Corporation) served as both counter and reference electrodes, and GF/F borosilicate glass-fiber separators (Sigma-Aldrich) were wetted with 120 μL of electrolyte, after which the CR2032 cells were assembled and crimp-sealed in the argon-filled glovebox.

### 2.4. Electrochemical Measurements

Electrochemical measurements were performed using a multichannel potentiostat (SP-300, BioLogic) at room temperature. All potential were referenced versus $Li/Li^+$. Linear sweep voltammetry (LSV) was performed after equilibration at open-circuit potential by anodically sweeping from 2.8 to 5.0 V at 0.1 mV $s^{-1}$. Cyclic voltammetry (CV) was performed between 3.0 and 4.4 V at 0.1 mV $s^{-1}$ for three consecutive cycles. Chronoamperometry (CA) was conducted by holding the working electrode at 4.4 V for 30 h after open-circuit equilibration. Galvanostatic charge-discharge cycling with potential limitation (GCPL) was performed using NMC811||Li CR2032 half cells, each containing 120 μL of the respective electrolyte. Cells were cycled between 3.0 and 4.4 V at 0.1 C for both charge and discharge.

### 2.5. Confocal Raman Spectroscopy

Confocal Raman spectroscopy was performed at room temperature using a Raman microscope (LabRAM HR 3D-capable Raman spectroscopy, Horiba), which has been used in our previous studies.[32–36] The instrument was equipped with a 633 nm excitation laser operated at ~35 mW, applied either at full power or attenuated to ~3.5 mW. Electrolyte droplets were drop-cast onto Si substrates, and the laser was focused onto the droplet-covered Si surface using a 20× objective (numerical aperture: 0.40; working distance: 12 mm). Unless otherwise stated, spectra were collected using a 600 grooves $mm^{-1}$ grating with an integration time of 200 s per accumulation over a total of three accumulations. Baseline correction and peak fitting were performed using *Fityk*. Spectral calibration was performed using the Si peak from the substrate, and Raman band assignments were based on previously reported literature.

### 2.6. Viscosity Measurement

Electrolyte viscosity was measured at 25 °C using a DHR-3 rotational rheometer (TA Instruments) with a 40 mm cone-and-plate geometry. Steady-shear measurements were performed over shear rates of 0.1–1000 $s^{-1}$ using five data points per decade for 1.0, 2.5, and 4.0 M LiFSI in EC/DEC (1:1 by volume) and DME. Prior to each measurement, the sample was allowed to equilibrate at 25 °C in the rheometer, and measurements were performed at ambient pressure.

### 2.7. Surface Morphology Characterization

Post-mortem surface morphology was characterized by scanning electron microscopy (SEM) and laser-scanning confocal microscopy. SEM images were acquired using a Hitachi S-4800 at accelerating voltages of 1.0–5.0 kV and probe currents of 10–20 μA. Three-dimensional surface profiles and optical images were acquired using a VK-X1000 laser-scanning confocal microscope (Keyence) equipped with a 404 nm laser.

## 3. Results and Discussion

### 3.1. Concentration-Dependent $Li^+$–$FSI^-$ Coordination and Electrolyte Properties

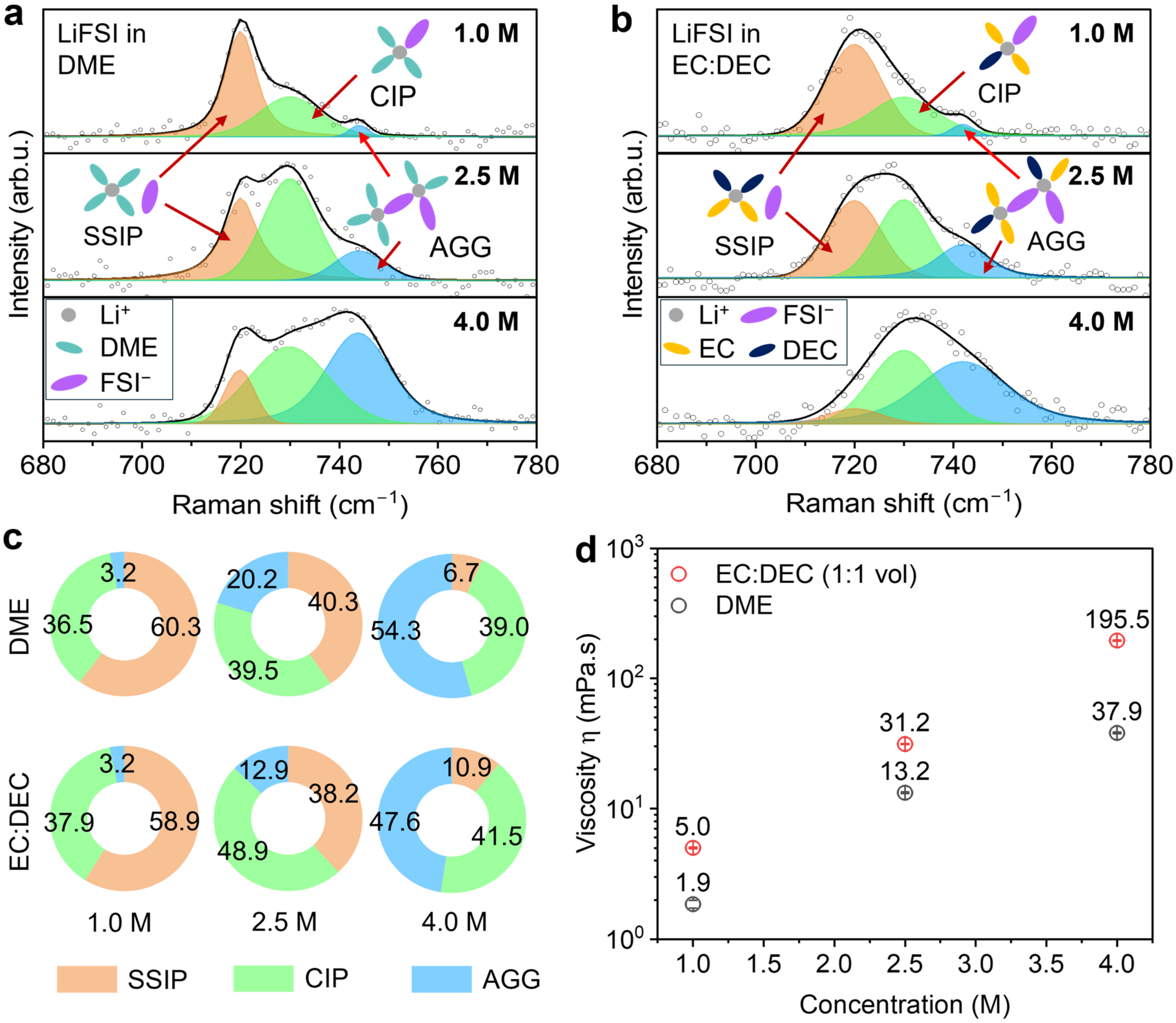

**Figure 1.** Raman analysis of $Li^+$–$FSI^-$ coordination and viscosity of LiFSI-based electrolytes. (a,b) Raman spectra with spectral deconvolution of LiFSI in DME (a) and EC:DEC (1:1 by volume) (b) at different concentrations. Black scattered points denote raw data. Orange, green, and blue areas correspond to solvent-separated ion pair (SSIP), contact ion pair (CIP), and ion aggregate (AGG) coordination configurations, respectively. The black line is the sum of all fitting components. (c) Area fractions (in percentage) of SSIP, CIP, and AGG coordination configurations in the six electrolytes. (d) Viscosity as a function of LiFSI concentration for EC:DEC and DME electrolytes, measured at 25 °C. Error bars represent the standard deviation of viscosity values measured across the tested shear-rate range.

To determine how LiFSI concentration affects the bulk coordination environments, we first characterized $Li^+$–$FSI^-$ coordination in carbonate- and ether-based electrolytes using Raman spectroscopy (Figure 1). The Raman spectra revealed a pronounced concentration-dependent reorganization of $Li^+$–$FSI^-$ coordination in both solvent systems. The $FSI^-$ S–N–S symmetric stretching band in the 680–780 $cm^{-1}$ region was deconvoluted into SSIP (~720 $cm^{-1}$), CIP (~730 $cm^{-1}$), and AGG (~744 $cm^{-1}$) components.[31,37–39] The relative population of each coordination configuration was estimated from the integrated area of the corresponding fitted Raman components. In both EC:DEC and DME-based electrolytes, increasing salt concentration redistributed spectral area from SSIP toward AGG, indicating progressively stronger $Li^{+}$–$FSI^{-}$ coordination. In DME, the SSIP area fraction decreased from 60.3% at 1.0 M to 6.7% at 4.0 M, while the AGG fraction increased from 3.2% to 54.3%. LiFSI/EC:DEC electrolytes exhibited a similar trend, with the SSIP population decreasing from 58.9% to 10.9% and AGG increasing from 3.2% to 47.6% as the concentration increased from 1.0 to 4.0 M. The 2.5 M electrolytes exhibited intermediate SSIP, CIP, and AGG distributions between those observed at 1.0 and 4.0 M. Representative SSIP, CIP, and AGG coordination motifs across the three LiFSI concentrations and both solvent systems are illustrated in Figure S1. These measurements established a concentration-dependent transition toward more strongly associated, anion-rich coordination configurations in the bulk electrolyte.

The structural evolution of electrolytes was accompanied by a marked increase in viscosity (Figure 1d): from 5.0 to 195.5 mPa·s for LiFSI in EC:DEC and from 1.9 to 37.9 mPa·s in DME as the concentration increased from 1.0 to 4.0 M. At each concentration, EC:DEC remained more viscous than DME.

Together, Raman and rheological measurements showed that increasing LiFSI concentration simultaneously altered bulk ion association and molecular transport, providing a basis for understanding the electrolyte-dependent anodic stability at electrode interfaces.

## 3.2. Hardware-Dependent Anodic Stability

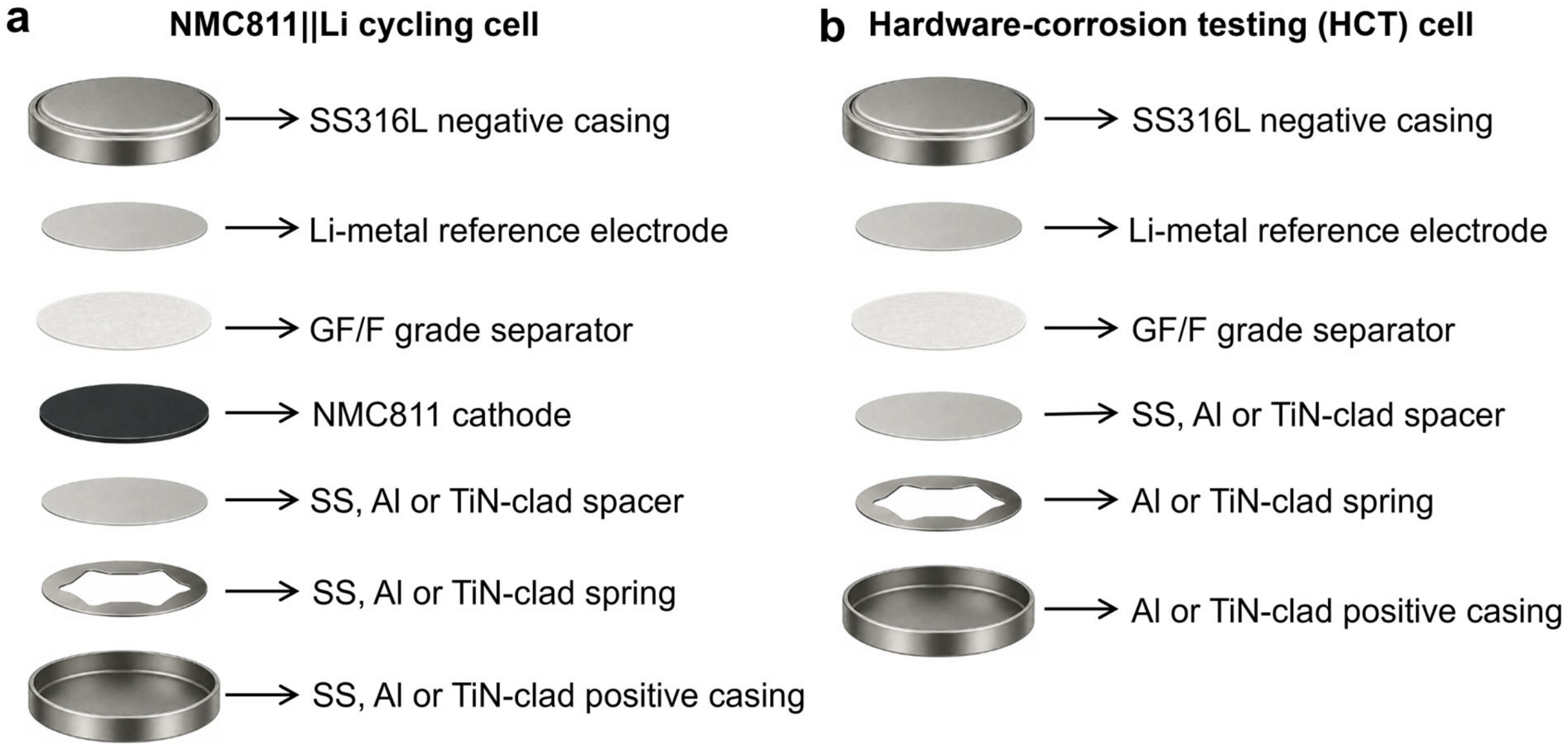

**Figure 2.** Coin-cell configurations used for electrochemical measurements. (a) Exploded schematic of the NMC811||Li cycling cell, consisting of an SS negative casing, Li-metal counter/reference electrode, GF/F separator, NMC811 cathode, and positive-terminal hardware

comprising a spacer, spring, and positive casing made of SS, Al, or TiN-cladded material as specified for each experiment. (b) Exploded schematic of the hardware-corrosion testing (HCT) cell used for electrochemical corrosion measurements. The components are identical to those in the NMC811||Li cycling cell in (a), except that the NMC811 cathode is absent. The SS, Al, or TiN-clad spacer serves as the working electrode in the HCT cell. The schematic illustrations in this figure were generated with assistance from ChatGPT (OpenAI) based on author-provided descriptions and were subsequently reviewed and edited by the authors.

Having established the concentration-dependent evolution of bulk electrolyte coordination and viscosity, we next examined how anodic stability depends on electrolyte formulation and cell hardware material. To distinguish corrosion of the intentionally exposed test surface from parasitic reactions of the surrounding coin-cell hardware, we designed two geometry-matched CR2032 configurations (Figure 2). The NMC811||Li cycling cell was used to evaluate the influence of hardware on battery cycling, whereas the hardware-corrosion testing (HCT) cell was used for electrochemical corrosion measurements with stainless steel, aluminum, or TiN as the intentionally exposed working surface.

The suitability of TiN as a low-corrosion background hardware material was independently evaluated before the corrosion measurements of SS and Al-based systems. TiN-coated CR2032 components and the resulting NMC811||Li cycling results in a conventional $LiPF_6$/carbonate electrolyte are shown in Figure S2, revealing stable cell operation. In addition, non-faradaic cycling voltammetry measurements showed comparable double-layer capacitances for Al and TiN in both EC:DEC and DME electrolytes, with Al/TiN capacitance ratios of 1.11 and 1.08, respectively (Figures S3 and S4). These measurements indicate comparable interfacial charging responses and support the use of TiN to coat the cell hardware to minimize electrochemical background without introducing a noticeable difference in accessible interfacial area.

Using the HCT cell shown in Figure 2b, we performed LSV across all six LiFSI electrolytes with stainless steel, aluminum, or TiN as the intentionally exposed working surface (Figure 3). The same electrolyte exhibited markedly different anodic stability depending on the exposed hardware material. Stainless steel produced the largest anodic response across all six formulations, with current increasing sharply above ~3.9 V versus $Li/Li^+$ in both EC:DEC and DME. This potential lies within the charged-state operating window of Ni-rich layered oxide cathodes, highlighting the practical relevance of stainless-steel corrosion under high-voltage conditions. The response is consistent with destabilization of the Cr-rich passive layer and subsequent formation, dissolution, and transport of Fe-containing corrosion products.[12,22] Despite this strong hardware dependence, increasing LiFSI concentration produced a consistent stabilization effect across both solvent systems: the stainless-steel anodic current decreased substantially and the onset of pronounced anodic current shifted toward higher potentials. This concentration dependence occurred alongside the bulk transition toward more strongly associated $Li^+$–$FSI^-$ coordination and sharply increased viscosity identified in Figure 1, indicating that corrosion suppression accompanies substantial changes in the overall electrolyte environment as LiFSI concentration increases.

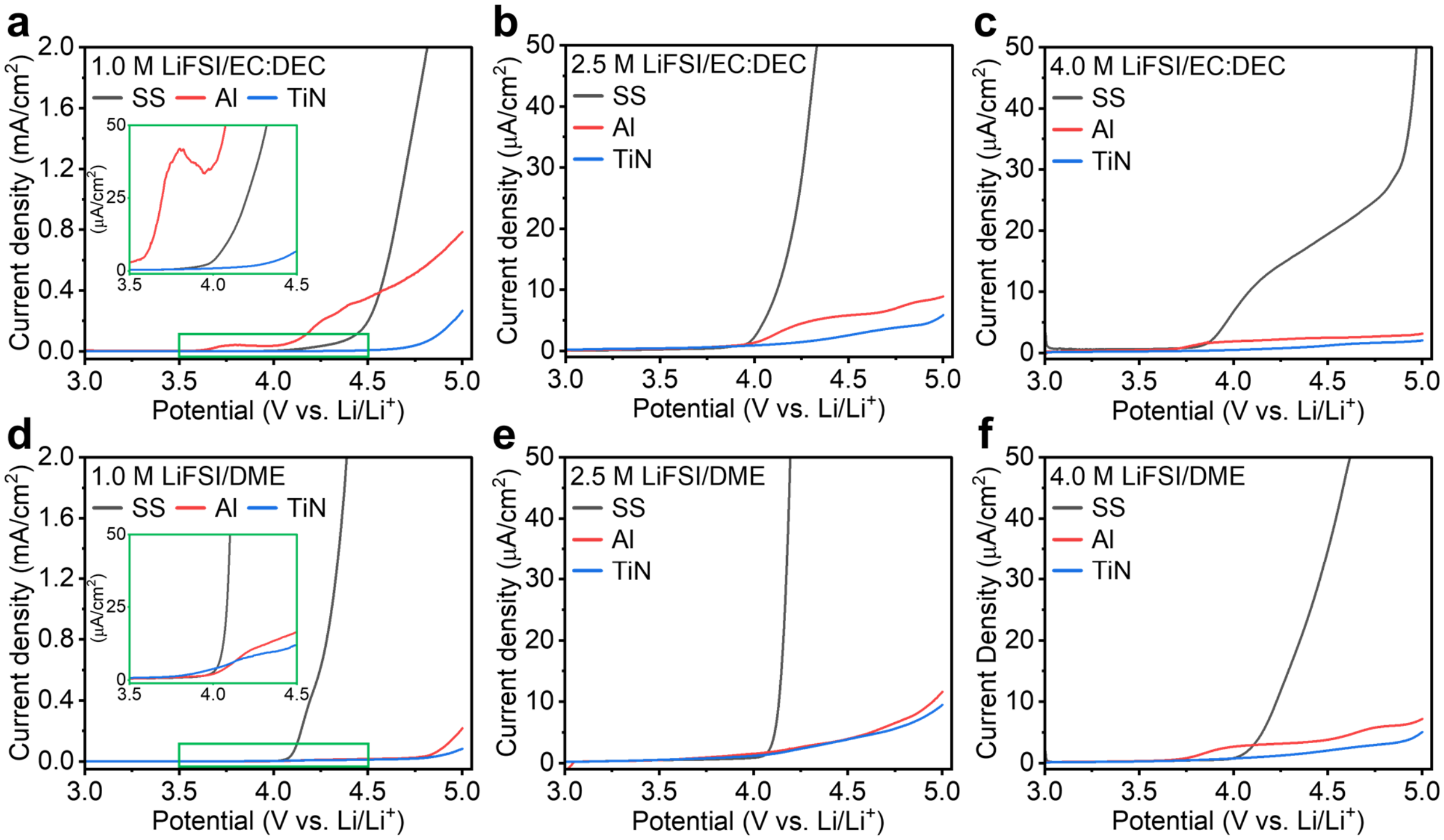

**Figure 3.** Hardware-dependent anodic stability of LiFSI electrolytes. (a–c) Linear sweep voltammograms collected at 0.1 mV $s^{-1}$ using geometry-matched HCT cells with SS, Al, and TiN as the primary exposed surfaces in EC:DEC (1:1 by volume) containing 1.0 M (a), 2.5 M (b), and 4.0 M (c) LiFSI. (d–f) Corresponding measurements in DME containing 1.0 M (d), 2.5 M (e), and 4.0 M (f) LiFSI.

### 3.3.Post-Mortem Validation of Concentration-Dependent Corrosion

To determine whether the pronounced anodic response of stainless steel observed by LSV translates into abnormal battery cycling and physical corrosion, we next examined NMC811||Li cells using the cycling-cell configuration shown in Figure 2a (Figure 4). Potential–time profiles over the first 40 h, corresponding to approximately two nominal C/10 charge/discharge cycles, revealed a strong dependence on electrolyte formulation. The reference cell containing 1.0 M $LiPF_6$ in EC:EMC:DEC (1:1:1 by volume) exhibited a symmetric charge/discharge profile. In contrast, cells containing dilute LiFSI electrolytes showed pronounced deviations from this behavior, with the most severe distortion observed for 1.0 M LiFSI in DME. Increasing LiFSI concentration substantially improved the cycling response in both solvent systems, with the 4.0 M electrolytes exhibiting potential–time profiles that more closely approached the regular behavior of the $LiPF_6$ reference cell. At comparable LiFSI concentrations, the deviation from the reference behavior was more pronounced in DME than in EC:DEC, consistent with the greater stainless-steel anodic response observed in DME at higher potentials (Figure 3).

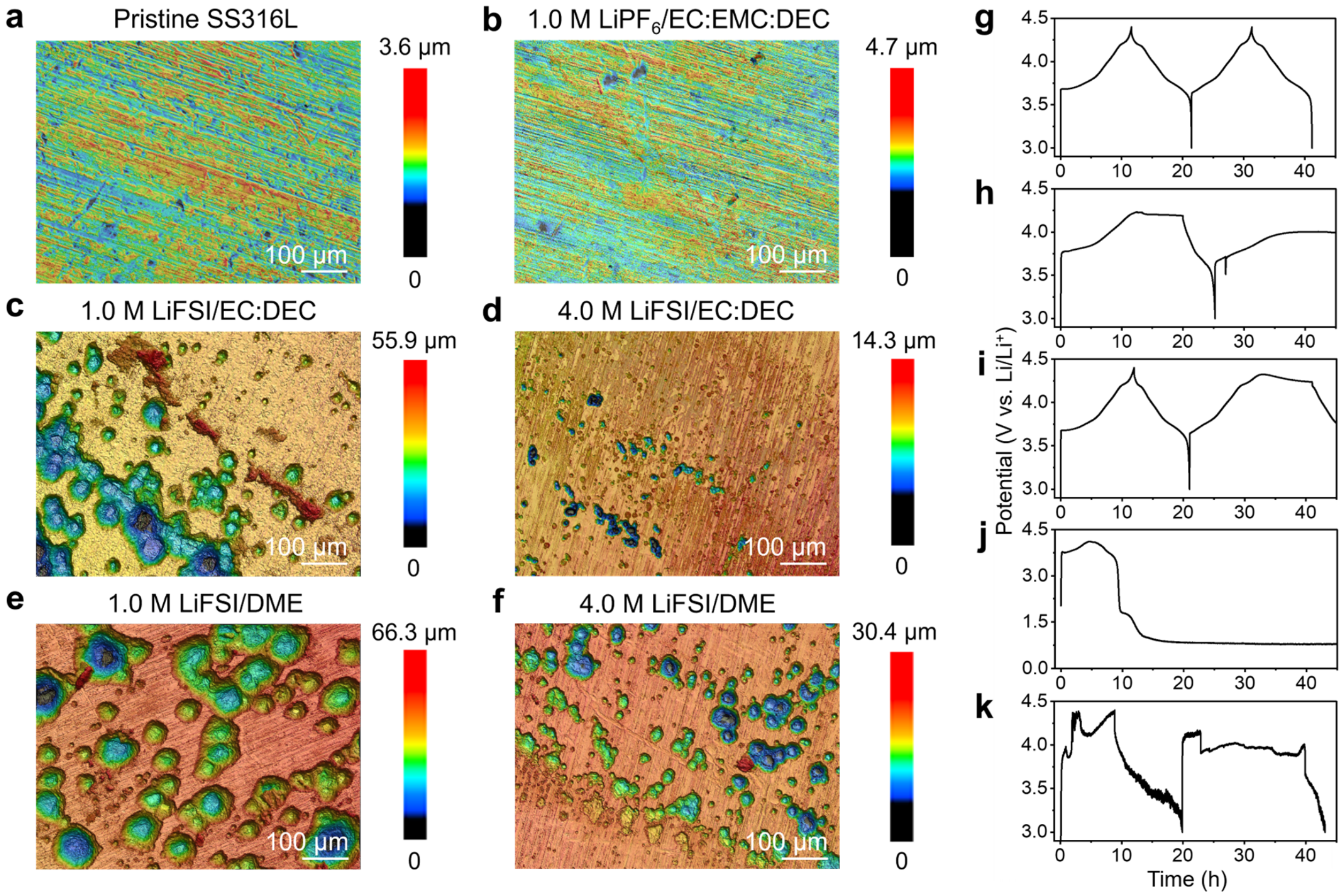

**Figure 4.** Post-mortem surface-height maps of SS316L components and cycling profiles of NMC811||Li cells assembled using the configuration shown in Figure 2a. (a) Laser-scanning confocal microscopy surface-height maps of pristine SS316L. (b–f) Surface-height maps of SS316L components recovered from cells containing (b) 1.0 M $LiPF_6$ in EC:EMC:DEC (1:1:1 by volume), (c) 1.0 M LiFSI in EC:DEC, (d) 4.0 M LiFSI in EC:DEC, (e) 1.0 M LiFSI in DME, and (f) 4.0 M LiFSI in DME. The EC:DEC ratio was 1:1 by volume. (g–k) Potential–time profiles over the first 40 h of galvanostatic cycling at 0.1 C with voltage limits of 3.0 and 4.4 V versus $Li/Li^+$. Panels (g), (h), (i), (j), and (k) correspond to the electrolyte conditions in panels (b), (c), (d), (e), and (f), respectively. The common 40 h window corresponds to approximately two nominal charge–discharge cycles at C/10. Corresponding optical micrographs are provided in Figure S5.

Post-mortem laser-scanning confocal microscopy provided corresponding morphological evidence. SS316L recovered from the reference $LiPF_6$ cell retained a comparatively smooth surface, whereas components exposed to dilute LiFSI electrolytes exhibited extensive localized attack, pitting, and surface roughening. Increasing LiFSI concentration markedly reduced these corrosion features in both solvent systems. The correspondence between the irregular cycling behavior, the anodic response measured by LSV, and the post-mortem surface morphology therefore showed that the improved electrochemical behavior at higher LiFSI concentration was accompanied by reduced physical corrosion of the stainless-steel hardware.

Replacing stainless steel with Al markedly reduced the current across all six formulations (Figures 3a–f), consistent with the greater resistance of Al to anodic corrosion under these conditions.

Nevertheless, measurable anodic currents remained in all electrolytes, indicating that interfacial reactions persisted despite the lack of severe corrosion. Increasing LiFSI concentration progressively suppressed the Al response, with substantially lower currents at 2.5 M and a further reduction in anodic current at 4.0 M (Figures 3). Post-mortem characterization showed a corresponding decrease in surface degradation with increasing LiFSI concentration (Figures 5, S6 and S7). Thus, despite the large difference in absolute corrosion susceptibility between stainless steel and aluminum, increasing LiFSI concentration consistently stabilizes both metallic interfaces. This trend agrees with previous reports that concentrated imide electrolytes suppress Al corrosion through changes in ion association and the formation of fluorinated passivation products[1,20] although direct comparisons of different hardware materials under identical electrolyte and cell conditions have remained limited.

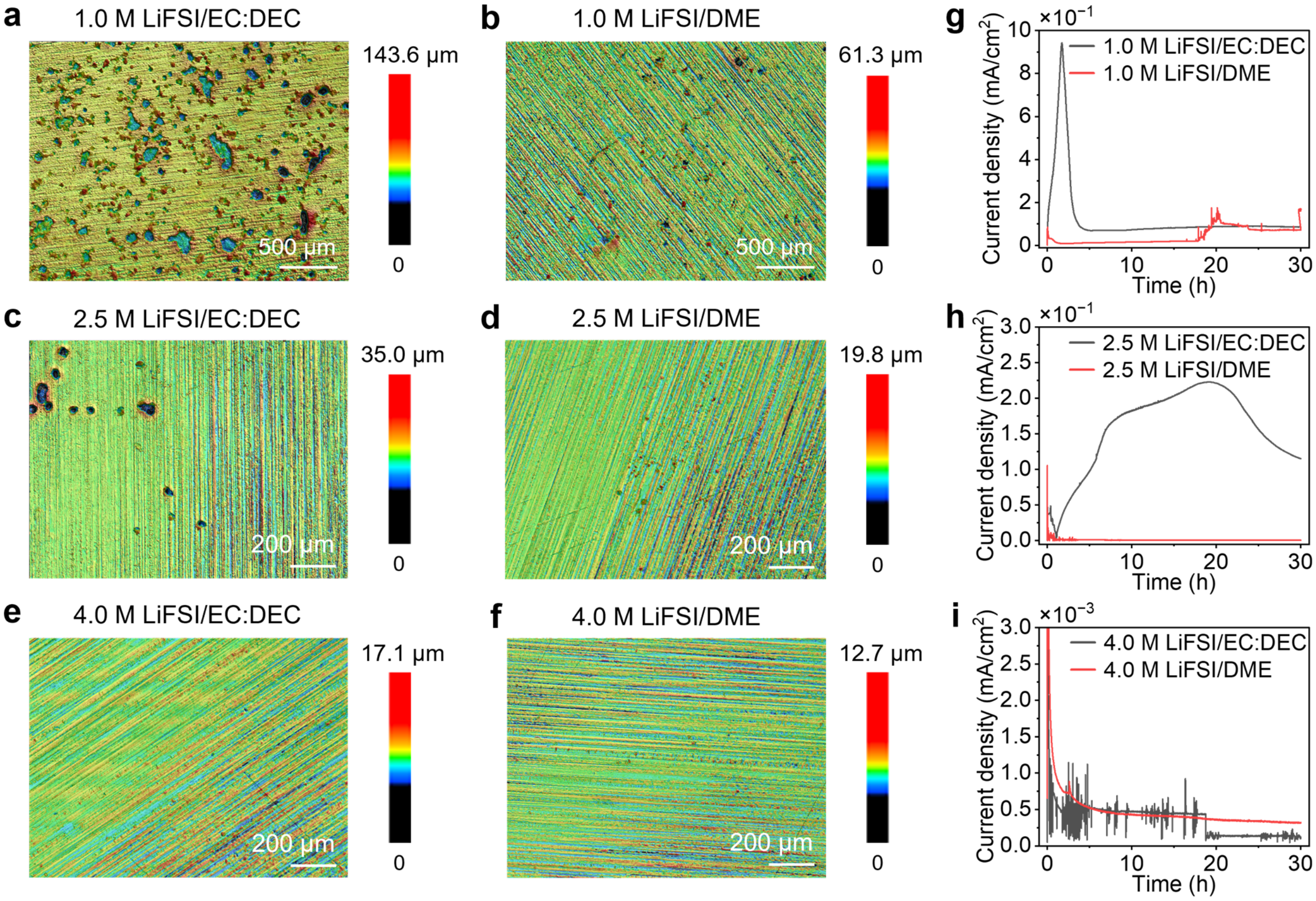

**Figure 5.** Post-mortem surface-profile characterization and chronoamperometric response of aluminum electrodes in LiFSI electrolytes. (a–f) Laser-scanning confocal microscopy surface-height maps of Al working electrodes recovered after potentiostatic polarization at 4.4 V versus $Li/Li^+$ for 30 h in (a,c,e) 1.0, 2.5, and 4.0 M LiFSI in EC:DEC (1:1 by volume) and (b,d,f) the corresponding LiFSI concentrations in DME, respectively. (g–i) Current density–time profiles recorded during the 30 h potentiostatic holds in EC:DEC (1:1 by volume) and DME electrolytes containing (g) 1.0 M, (h) 2.5 M, and (i) 4.0 M LiFSI. All measurements were performed using the HCT cell configuration shown in Figure 2b, with Al as the working electrode.

TiN provided a contrasting response, with consistently minimal anodic current across all six electrolyte formulations (Figure 3a–f). Its anodic current remained lower than that measured on stainless steel and aluminum throughout the investigated potential window and across all six electrolyte formulations. This low anodic activity supports the use of TiN as a low-current hardware platform for evaluating corrosion at intentionally exposed test surfaces.[40] The comparison between stainless steel, aluminum, and TiN therefore demonstrates that the anodic stability measured for LiFSI electrolytes depends strongly on the identity of the exposed hardware surface.

### 3.4. Substrate-Dependent Solvent Effects

For aluminum, the solvent effect was most evident in the dilute 1.0 M electrolytes, where DME produced a lower anodic current than EC:DEC (Figure 3a,d). At 2.5 and 4.0 M, the anodic responses in the two solvent systems became comparable, with only minor differences observed (Figure 3b,c,e,f). The lower anodic response in 1.0 M DME is consistent with the established solvent dependence of Al corrosion in imide electrolytes, where ether-based environments can limit the dissolution and transport of Al-containing corrosion products and thereby favor their interfacial retention and passivation.[16] Post-mortem characterization after 30 h polarization at 4.4 V versus $Li/Li^+$ supports the electrochemical trend (Figure 5). Severe localized corrosion was observed in 1.0 M EC:DEC (Figure 5a), whereas substantially less surface degradation was observed in 1.0 M DME (Figure 5b), consistent with the lower anodic current measured electrochemically. At 2.5 M, the Keyence surface height maps showed less pronounced localized surface degradation in DME than in EC:DEC (Figure 5c,d). At 4.0 M, neither solvent systems showed obvious corrosion features in the surface height maps (Figure 5e,f), consistent with the similarly low anodic currents measured by LSV (Figure 3c,f). Overall, Al corrosion was more pronounced in EC:DEC than in DME at lower LiFSI concentrations, with the clearest difference at 1.0 M.

Stainless steel exhibited a distinct solvent-dependent response. Although increasing LiFSI concentration suppressed its anodic response in both solvent systems, DME produced higher anodic currents than EC:DEC over the high-potential region (> ~4.3 V versus $Li/Li^+$) of the scan (Figure 3). Potentiostatic polarization further confirmed this trend, with stainless steel electrodes in DME accumulating greater anodic charge than those in EC:DEC (Figure S8). Cyclic voltammetry with successive potential cycles similarly showed higher anodic currents in DME across all LiFSI concentrations (Figure S9). Post-mortem characterization provided complementary morphological evidence, with stainless steel exposed to DME exhibiting more extensive localized attack and surface roughening than in the corresponding carbonate electrolyte (Figure 4).

The distinct solvent effects observed for aluminum and stainless steel indicate that bulk electrolyte properties alone cannot account for the corrosion behavior. Instead, the response likely also depends on substrate-specific interfacial processes, consistent with our previous studies highlighting the importance of molecular organization at electrified interfaces.[34,41] Differences in passive-film stability and the dissolution or retention of corrosion products may therefore contribute to the contrasting solvent responses observed here. Thus, an electrolyte formulation that suppresses corrosion of one metallic component does not necessarily provide equivalent protection for another.

## 3.5. Influence of Cell Hardware on Long-Term NMC811 Cycling

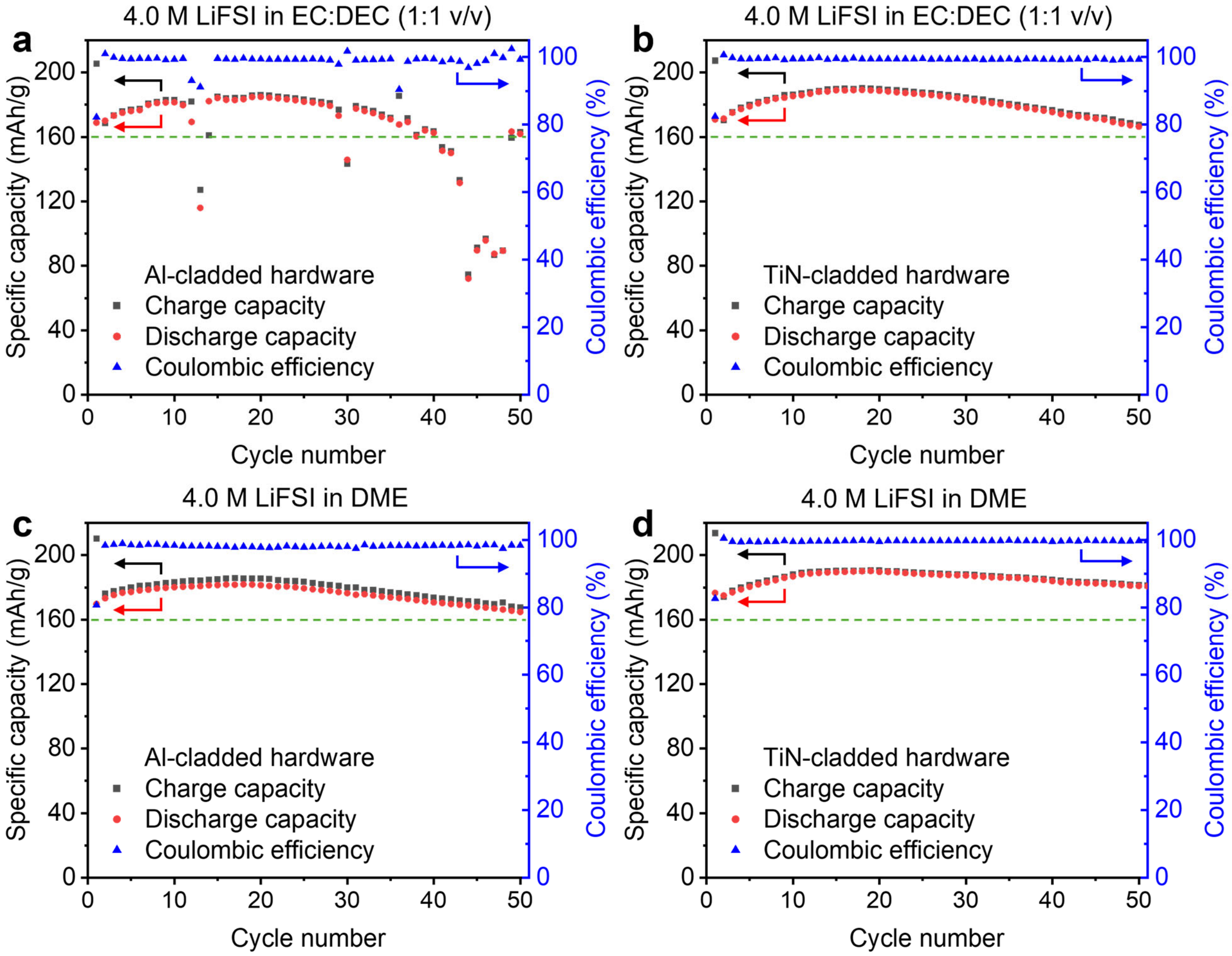

**Figure 6.** Long-term cycling of NMC811||Li half cells with Al- and TiN-cladded coin-cell hardware in concentrated electrolytes. (a–d) Charge and discharge specific capacities and corresponding Coulombic efficiencies of NMC811||Li half cells cycled in 4.0 M LiFSI in EC:DEC (1:1 by volume) using Al- (a) and TiN-cladded (b) coin-cell hardware, and in 4.0 M LiFSI in DME using Al- (c) and TiN-cladded (d) coin-cell hardware. Cells were cycled at 0.1 C between 3.0 and 4.4 V versus $Li/Li^+$.

To assess how anodic hardware stability affects sustained cycling, we cycled NMC811||Li half cells at 0.1 C between 3.0 and 4.4 V versus $Li/Li^+$ using Al-cladded or TiN-coated coin-cell hardware into two 4.0 M LiFSI electrolytes (Figures 2a and 6). The corresponding galvanostatic charge–discharge profiles for all 50 cycles are provided in Figure S11. The all-stainless-steel

control cells failed to reach 4.4 V on the first charge in LiFSI/EC:DEC at each concentration tested (Figure S10). In comparison, the Al-cladded cell in 4.0 M LiFSI/EC:DEC reached the 4.4 V cutoff and completed 50 cycles, but exhibited pronounced fluctuations in charge and discharge capacity and intermittent departures in Coulombic efficiency (CE) (Figure 6a). Its discharge capacity peaked at 184.9 mAh $g^{-1}$ in cycle 20, dropped to 72.1 mAh $g^{-1}$ in cycle 44, and recovered to 161.9 mAh $g^{-1}$ by cycle 50. This partial recovery, together with the suppression of pronounced Al corrosion at 4.0 M (Figure 5), suggests that residual reactions involving the Al hardware may still perturb cycling. The TiN-coated cell showed a smoother decline from a peak of 189.1 mAh $g^{-1}$ to 166.4 mAh $g^{-1}$ at cycle 50 (Figure 6b). Both cells retained about 88% of their respective peak capacities. The principal difference was the size of the excursions during cycling. Over cycles 2–50, CE ranged from 90.45 to 113.22% with Al and from 99.05 to 100.68% with TiN.

In 4.0 M LiFSI/DME, both cells showed a gradual rise in discharge capacity followed by a steady decline (Figures 6c,d). The Al-cladded and TiN-coated cells reached peak discharge capacities of 181.9 and 190.2 mAh $g^{-1}$ in cycles 18 and 19, respectively. At cycle 50, they delivered 164.8 and 180.9 mAh $g^{-1}$, corresponding to 90.6 and 95.2% of their respective peaks. Over cycles 2–50, mean CE increased from 98.18% with Al (range 97.48–98.90%) to 99.64% with TiN (range 99.39–100.49%). Although no obvious corrosion features were observed in the Al surface-height maps after polarization in either 4.0 M electrolyte (Figure 5e,f), higher-magnification SEM revealed subtle surface changes relative to pristine Al after a 30 h hold at 4.4 V versus $Li/Li^+$ (Figure S12). These observations are consistent with residual interfacial reactions even when pronounced corrosion is suppressed. Together with the cycling results, they suggest that residual hardware-associated reactions may contribute to performance differences under highly concentrated conditions. The benefit associated with TiN-coated hardware depended on the electrolyte, appearing primarily as reduced capacity and CE fluctuations in EC:DEC and as higher mean CE and capacity retention in DME.

To benchmark the TiN-coated cells against conventional carbonate operation, we compared their cycling response with that of NMC811||Li cells tested in $LiPF_6$-based electrolytes. Moon et al. cycled NMC 811||Li coin cells with Al-clad cases in 1.0 M $LiPF_6$ in EC:DEC at 0.1 C between 3.0 and 4.4 V, matching the rate and voltage limits used here. Their $LiPF_6$ control showed gradual capacity fade and delivered approximately 185–190 mAh $g^{-1}$ at cycle 50.[42] Under the same nominal cycling conditions, our TiN-coated cells in 4.0 M LiFSI EC/DEC and 4.0 M LiFSI/DME delivered 166.4 and 180.9 mAh $g^{-1}$ at cycle 50, respectively (Figures 6b,d). Thus, the DME cell approached the published carbonate benchmark, whereas the EC:DEC cell showed a larger capacity deficit.

In our own control experiments under the same cycling conditions, cells containing 1.0 M $LiPF_6$ in EC:EMC:DEC (1:1:1 by volume) delivered approximately 190 mAh $g^{-1}$ after the first cycle, with CE delivered near 100% (Figure S2d,f). By cycle 10, the TiN-coated cells in 4.0 M LiFSI/EC:DEC and 4.0 M LiFSI/DME delivered 185.3 and 186.8 mAh $g^{-1}$, respectively (Figure 6b,d). Their mean Coulombic efficiencies over cycles 2–50 were 99.46% and 99.64%, respectively. With TiN-coated hardware, both LiFSI electrolytes therefore supported early-cycle capacities close to those of the conventional carbonate controls and smooth cycling through 50 cycles, with the DME cell retaining more capacity.

## 3.6. Overall Corrosion Trends in LiFSI Electrolytes

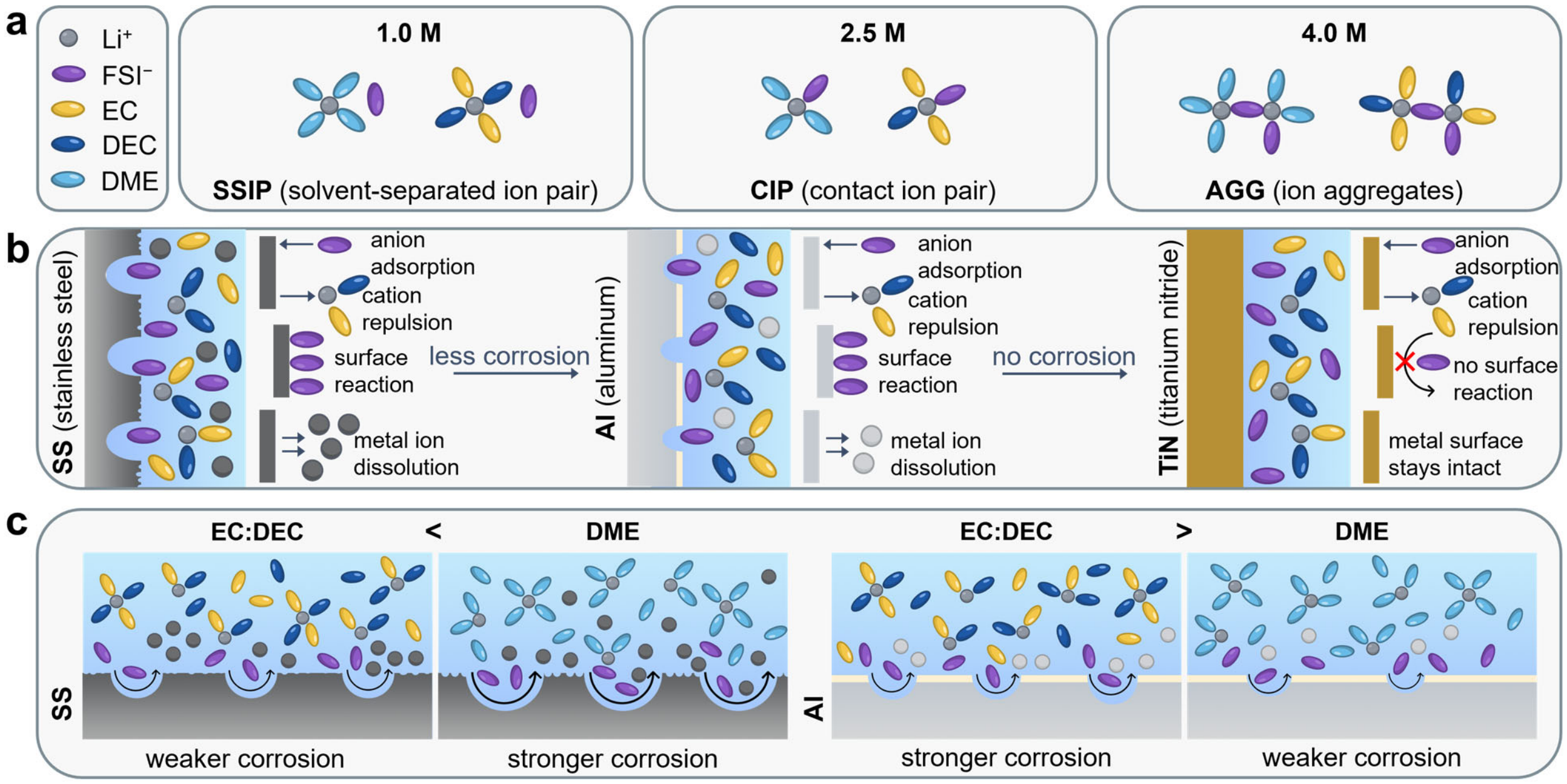

**Figure 7.** Summary of concentration-, hardware-, and solvent-dependent anodic corrosion in LiFSI-based electrolytes. (a) Concentration effect: increasing LiFSI concentration shifts the bulk coordination configuration from predominantly SSIP toward CIP and AGG structures and is accompanied by suppressed anodic corrosion. (b) Hardware effect: schematic comparison of the distinct anodic responses of SS, Al, and TiN, illustrating severe corrosion of SS, intermediate and formulation-dependent behavior of Al, and minimal anodic response of TiN under the tested conditions. (c) Solvent effect: schematic comparison of the metal-specific corrosion response in EC:DEC and DME, with DME suppressing Al corrosion but intensifying SS degradation relative to EC:DEC.

The combined results can be summarized by three distinct but coupled trends (Figure 7). First, increasing LiFSI concentration produces a broadly consistent stabilization of both stainless steel and aluminum, occurring alongside the transition toward more strongly associated, anion-rich bulk coordination configurations and increased viscosity identified in Figure 1. Second, anodic stability depends strongly on hardware identity: stainless steel exhibits the greatest corrosion susceptibility, aluminum shows substantially lower but formulation-dependent degradation, and TiN maintains a minimal anodic response across the tested electrolyte space (Figures 3–6). Third, unlike the concentration effect, the influence of solvent identity is metal-specific. DME mitigates aluminum corrosion relative to EC:DEC but produces substantially greater stainless-steel degradation. Together, these trends show that anodic stability in LiFSI electrolytes cannot be assigned to electrolyte formulation alone but emerges from the coupled effects of concentration-dependent bulk electrolyte properties and metal-specific interfacial chemistry.

# 4. Conclusions

The results establish electrolyte formulation and hardware identity as coupled parameters governing anodic corrosion in LiFSI-based electrolytes. By combining bulk electrolyte characterization with hardware-resolved electrochemical measurements and post-mortem measurements, we show that corrosion depends on both concentration-dependent changes in electrolyte properties and metal-specific interfacial chemistry. Importantly, the same electrolyte formulation can exhibit markedly different anodic stability depending on the exposed metallic surface, demonstrating that electrolyte stability cannot be evaluated independently of cell hardware.

In addition to electrolyte formulation, TiN-coated hardware provides a strategy for minimizing hardware-induced parasitic reactions. The improved Coulombic efficiency and cycling stability of lithium-ion batteries observed with TiN-coated hardware relative to Al-clad hardware indicate that suppressing low-level hardware-associated reactions can measurably influence long-term cell performance. These results show that hardware selection can influence overall electrochemical stability and should therefore be considered together with electrolyte formulation when designing cells for high-voltage operation.

# ASSOCIATED CONTENT

## Supporting Information

The Supporting Information is available free of charge online.

Figure S1, representative solvation structures of LiFSI electrolytes with varying salt concentration and solvent identity; Figure S2, TiN-coated coin-cell hardware and electrochemical validation in a conventional carbonate electrolyte; Figure S3, non-faradaic electrochemical response of Al and TiN surfaces in LiFSI/EC:DEC electrolyte; Figure S4, non-faradaic electrochemical response of Al and TiN surfaces in LiFSI/DME electrolyte; Figure S5, post-mortem optical characterization of stainless-steel electrodes after electrochemical cycling; Figure S6, post-mortem optical characterization of aluminum electrodes after potentiostatic polarization; Figure S7, SEM characterization of Al foil surfaces after potentiostatic polarization in LiFSI electrolytes; Figure S8, potentiostatic polarization of stainless steel in LiFSI electrolytes; Figure S9, cyclic voltammetry of stainless steel in LiFSI electrolytes; Figure S10, galvanostatic charging of all-stainless-steel cells in LiFSI/EC:DEC (1:1 by volume) electrolytes; Figure S11, galvanostatic charge–discharge profiles over 50 cycles for the NMC811||Li half cells shown in Figure 6; Figure S12, high-magnification SEM characterization of Al foil surfaces before and after potentiostatic polarization in LiFSI electrolytes (PDF)

## Notes

The authors declare no competing financial interests.

## Acknowledgments

The authors acknowledge support from the National Science Foundation under Grant No. 2339175. J.K. acknowledges support from the PPG-MRL Graduate Research Assistantship Program. The experiments were performed in part in the Materials Research Laboratory at the University of Illinois. Generative AI (ChatGPT, OpenAI) was used to assist in creating the schematic illustrations shown in Figure 2 based on descriptions and iterative instructions provided by the authors.

## TOC Graphic

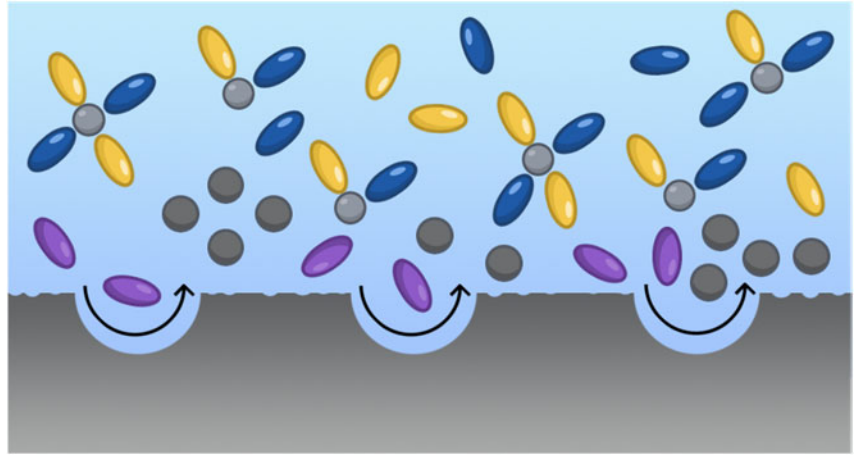